\documentclass[fleqn,a4paper,12pt]{article}
\usepackage{amssymb}
\usepackage{amsmath}
\usepackage[dvips]{graphicx}
\usepackage{epsfig}

\newcommand{\bab}{\end{gather}}

\newcommand{\p}{\partial}
\newcommand{\bea}{\begin{array}}
\newcommand{\eea}{\end{array}}
\newcommand{\beg}{\begin{gather}}

\catcode`@=11 \long
\def\@caption#1[#2]#3{\par\addcontentsline{\csname
ext@#1\endcsname}{#1} {\protect\numberline{\csname
the#1\endcsname}{\ignorespaces #2}} \begingroup \small
\@parboxrestore \@makecaption{\csname fnum@#1\endcsname}
{\ignorespaces #3}\par \endgroup} \catcode`@=12

\newcommand{\la}{\label}

\catcode`@=11 \long
\def\@caption#1[#2]#3{\par\addcontentsline{\csname
ext@#1\endcsname}{#1} {\protect\numberline{\csname
the#1\endcsname}{\ignorespaces #2}} \begingroup \small
\@parboxrestore \@makecaption{\csname fnum@#1\endcsname}
{\ignorespaces #3}\par \endgroup} \catcode`@=12

\begin{document}

\allowdisplaybreaks
 \begin{titlepage} \vskip 2cm

\begin{center} {\Large\bf Integrable and superintegrable systems in two dimensions }

 \vskip 3cm {\bf {A. G. Nikitin }\footnote{E-mail:
{\tt nikitin@imath.kiev.ua} }
\vskip 5pt {\sl Institute of Mathematics, National Academy of
Sciences of Ukraine,\\ 3 Tereshchenkivs'ka Street, Kyiv-4, Ukraine,
01024\\}}\end{center}
\vskip .5cm \rm
\begin{abstract} { The complete classification of the 2d systems with second order integrability is presented. These systems are integrable but not superintegrable.  Polynomial integrals of motion for   Post-Winternitz systems with $k=2$ and $k=4$ are constructed.}
\end{abstract}
\end{titlepage}
\section{Introduction\label{int}}Symmetries play the key role in theoretical physics and especially in quantum mechanics. The study of symmetries in quantum mechanics is a very  extended research field which  was developed by a number of outstanding scientists.

  Ones of the fundamental papers in this field had been published as long as sixty years ago by Yakov Smorodinsky and  his collaborators, and they are papers \cite{wint1,wint2} and  their more extended versions. These papers started a very fruitful research field of higher symmetries of Schr\"odinger equations.

 Papers \cite{wint1, wint2} were very  seminal indeed and gave rice to numerous fundamental researches,, see, e.g.,  paper \cite{Pog} and survey \cite{wint01}. In particular, integrable and superintegrable system with matrix potentials have been classified for both spin-orbit \cite{w6, w7, w8, Yu} and Pauli type interactions \cite{N5,  N1, N6}.   One of the modern trends is the search for the higher order integrals of motion \cite{Mar, Tur, Mar1, Mar2}, see also  \cite{AGN1} where the determining equations for such integrals were presented. Notice that in fact such search has very and very old roots, and the third order integrals of motion were classified before the second order ones \cite{n3:1}. However the completed classification of the systems admitted such integrals appears a bit latter \cite{Tsi, n3:3, n3:4}.

The second order integrals of motion which can be admitted  by the 2d Hamiltonian
had been classified long time ago   \cite{wint1,wint2}. The various aspects of the  third order integrals of motion were studied in \cite{n3:1, Mar1, Mar2, n3:3, n3:4}, the fourth order integrals of motion were discussed in \cite{n3:5, n3:6}. The modern trend is the study of some special integrals of motion of arbitrary order \cite{Mar} , \cite{Tur} and the systems with position dependent mass \cite{N23, N24, N25}.

The second order integrals in fact are elements of the common knowledge. In particular their role in the exact solvability is perfectly studied and generates a number of interesting generalizations. The same is true for the polynomial  algebras formed by them. Nevertheless there is a special point which at the best of my knowledge is still missing. And this point is the complete classification of the 2d systems which are integrable but not maximally integrable.

The main goal of the present paper is just the classification of such systems. In addition, we study the system with the higher order integrability and propose the algorithm for their classification which is not universal but rather convenient.

There are certain reasons to say that the higher order integrals of motion of Schr\"odinger equations are generated by the enveloping algebra of the Lie algebra of Euclid  group, since the highest order terms of these integrals belong to this algebra. So starting with $N$ order polynomials in generators of this group and solving the determining equations which are more or less easy deduced from the commutativity condition of the searched integral of motion with the Hamiltonian we can classify the systems admitting  integrals of order $N$. Just such approach (which we call direct) was used, e.g., in paper \cite{n3:5, n3:6} for classification of the systems with fourth order superintegrability.

But the direct approach  seems to be not effective for classification of systems with integrability  whose  order is  higher than four, since in this case we are supposed to deal with the determining equations including a great number of arbitrary parameters. And that is why the completed classification results were obtained only for very  particular classes of potentials, say, for such of them which are functions of $x_1$ and $x_2$ satisfying the condition $\p_{x_1}\p_{x_2}V(x_1,x_2)=0$  \cite{Mar1, Mar2}.

The idea we use in the present paper is to construct higher order integrals of motion starting start not with the Euclid algebra but with the polynomials of low order integrals of motion admitted by superintegrable systems. We show that such approach admits easy obtain the  known systems with higher order integrability and also makes it possible to find polynomial integrals of motion for the Post-Winternitz system \cite{n3:7}.

\section{More on 2d systems with second order integrability \la{sect1}}

Let us demonstrate the effectiveness of the proposed algorithm by its application to the 2d systems  admitting second order integrals of motion. It is convenient to search for such integrals in the following form \cite{AGN1} :
\begin{gather}\la{Q2}Q=\{P_1\{P_1,\mu^{11}\}\}+\{P_2\{P_2,\mu^{12}\}\}+\{P_1\{P_2,\mu^{22}\}\}
+4\mu^{00},\end{gather}
where $\mu^{ab} $ are unknown functions of spatial variables $x_1, x_2 $ and $\{P_a\{P_b,\mu^{ab}\}\}$  are double anticommutators.

By definition operator (\ref{Q2}) should commute with the 2d Hamiltonian
\begin{gather}\la{e1}H=P_1^2+P_2^2+V,  \  \ V=V(x_1,x_2)\end{gather}
Evaluating the commutator of operators (\ref{Q2}) and (\ref{e1}) and coefficients for the same powers of momenta we come to the following system of determining equations
\begin{gather}\la{DE1}\mu^{ab}_c+\mu^{bc}_a+\mu^{ca}_b=0,\\
\la{DE2}\begin{split}&2\mu^{11}V_1+\mu^{12}V_2-2\mu^{00}_1=0,  \\& 2\mu^{22}V_2+\mu^{11}V_1-2\mu^{00}_2=0\end{split}\end{gather}
where we denote $\p_1\mu^{11}=\mu^{11}_1,\p_2V=V_2,$ etc.

Let us search for the generic solution of system (\ref{DE1}), (\ref{DE2}).
Equations (\ref{DE1}) define the Killing tensor of the second rank. This tensor is the quadratic polynomial in $x_1, x_2$. Up to rotation transformations  its components can be chosen in  the following form:
\begin{gather}\la{Kil2}\begin{split}&\mu^{11} =\alpha x_2^2 +\beta x_2+\tilde \mu^{11},\\&\mu^{22} =\alpha x_1^2 -\beta x_1+\tilde \mu^{22},\\
&\mu^{12} =2\alpha x_1x_2 +\tilde \mu^{12}\end{split}\end{gather}
where $\alpha, \beta$ and $\tilde \mu^{(a,b)}$ are arbitrary constants satisfying the conditions
$\alpha\beta=0$ and $\beta\tilde \mu^{ab}=0.$

Let $\alpha\neq 0$ then parameter $\beta $ is trivial. Parameters $\tilde \mu^{(a,b)}$ are components of the symmetric tensor which can be chosen traceless  since  our symmetry is defined up to a term proportional to the Hamiltonian. Then, up to the rotation transformations the only nonzero parameter $\tilde \mu^{(a,b)}$ is $\tilde \mu^{(1,1)}=4\kappa$, and equations (\ref{DE2}) are reduced to the following form:
\begin{gather}\la{DE3}\begin{split}&2x_2^2V_1+(4\kappa -2x_1x_2)V_2-\mu^{(0,0)}_1=0,  \\&\ 2x_1^2V_2+(4\kappa -2x_1x_2)V_1-\mu^{(0,0)}_2=0.\end{split}\end{gather}

In the particular case $\kappa=0$ the system (\ref{DE3}) is easy integrated
and is solved by the following function:
\begin{gather}\la{SO1}V=F(r)+\frac{G(\varphi)}{r^2}, \  \mu^{(0,0)}=G(\varphi)\end{gather}
where $\varphi=\arctan\left(\frac{x_2}{x_1}\right), r^2=x_1^2+x_2^2$.
The related integral of motion looks as follows:
\begin{gather}\la{Q7}Q=Q_1=L^2+G(\varphi)\end{gather}
where $L=x_1P_2-x_2P_1$ is the orbital momentum operator.

The case when $\kappa\neq 0$ is more complicated. However there is a constructive way to construct its solutions.

The consistency condition for the related  system (\ref{DE3}) looks as follows:
\begin{gather}\la{CON1}(x_1x_2-2\kappa)(V_{11}-V_{22})+(x_2^2-x_1^2)V_{12}+3(x_2V_1-x_1V_2)=0.\end{gather}

Choosing new variables
\begin{gather}\la{Va}y_1=x_1x_2-\kappa, \ y_2=r^2\end{gather} we can transform equation (\ref{CON1}) to a more simple form:
\begin{gather}\la{CON2}y_1\tilde V_{11}+y_2\tilde V_{12}+4\kappa
 \tilde V_{22}+2\tilde V_1=0\end{gather}
where $\tilde V=V(y_1,y_2)$ and $\tilde V_{11}=\frac{\p_2 \tilde V}{\p y_1^2}$, etc.

 The generic solution of equation (\ref{CON2}) looks as follows:
 \begin{gather}\la{SO2}\tilde V=\frac{F\left(\sqrt{y_1^2-16\kappa y_2} +y_1\right)+G\left(\sqrt{y_1^2-16\kappa y_2} -y_1\right)}{\sqrt{y_1^2-16\kappa y_2}}\end{gather}
 where $F(.)$ and $G(.)$ are arbitrary functions of the arguments fixed in the brackets.

 Thus we discover an extended class of integrable (but not superintegrable) systems admitting second order integrals of motion, whose potentials are given by equation (\ref{SO2}).  The related integral of motion looks as follows
 \begin{gather}\la{Q1}Q=L_3^2+4\kappa P_1P_2+\mu^{(0,0)}\end{gather}
 where function $\mu^{(0,0)}$ is the  solution of equations (\ref{DE3}). The latter equations being rewritten in variables (\ref{Va}) are reduced to the following form:
 \begin{gather*}y_1\tilde V_1+\mu^{(0,0)}_2=0,\\y_2\tilde V_1+4\kappa \tilde V_2-\mu^{(0,0)}_1=0\end{gather*}
 and are solved by the following function:
 \begin{gather}\la{k5}\mu^{(0,0)}=\frac{y_1 F(\sqrt{y_2^2-16\kappa y_1} +y_1)}{(\sqrt{y_2^2-16\kappa y_1} +y_2)\sqrt{y_2^2-16\kappa y_1}}+\frac{y_1 G(\sqrt{y_2^2-16\kappa y_1} -y_1)}{(\sqrt{y_1^2-16\kappa y_2} -y_1)\sqrt{y_2^2-16\kappa y_1}}\end{gather}

  Consider now the case when parameter $\alpha$ in (\ref{Kil2}) is trivial and $\beta=1$. The related parameters $\kappa, \tilde\mu^{(2,0)}$ and $\tilde\mu^{(1,1)}$ can be trivialized via shifts of $x_2$ and $x_1$,  and the related equations (\ref{DE2}) take the following form:
  \begin{gather}\la{DE41}\begin{split}&x_2V_2+2\mu^{(0,0)}_1=0,\\&
  2x_1V_2-x_2V_1-2\mu^{(0,0)}_1=0.\end{split}\end{gather}

  The consistency condition for  system (\ref{DE4}) looks as follows:
   \begin{gather}\la{DE4}x_2(V_{11}-V_{22})-2x_1V_{12}-3V_2=0.\end{gather}

  The generic solution for system  (\ref{DE4}) looks as follows:
  \begin{gather}\la{SO3}V=\frac{\tilde F(r+x_1)+\tilde G(r-x_1)}{r}\end{gather}
    where $\tilde F(.)$ and $\tilde G(.)$ are arbitrary functions and $r=\sqrt{x_1^2+x_2^2}$.

    Equation (\ref{SO3}) represents the potentials for one more class of integrable but not superintegrable systems. The related integrals of motion have the following form
    \begin{gather}\la{QQ}Q=P_2L_3+L_3P_2+2\mu^{(0,0)}\end{gather}
    where  $\mu^{(0,0)}$ are functions satisfying equations (\ref{DE41}) which are easy integrated for any fixed functions $F(r+x_1)$ and $G(r-x_1)$. Moreover, it is possible to find their exact solutions without fixing these functions. As a result of rather sophisticated manipulations we find them in the following form:

    \begin{gather}\la{m1}\mu^{(0,0)}=-\frac {\tilde F(r+x_1)(r-x_1)+ \tilde G(r-x_1)(r+x_1)}{2r}.\end{gather}

    The last version of integrals of motion which we have to consider corresponds to trivial parameters $\alpha$ and $\beta$ in (\ref{Kil2}). In this case up to rotations we can restrict ourselves to trivial . Moreover, taking away from the integral of motion (\ref{Q2}) the Hamiltonian multiplied by $\tilde\mu^{(0,2)}$ we transform this integral to the form with the only nonzero parameter are
    $\tilde\mu^{(2,0)}$ which we chose to be equal to 1. The related equations (\ref{DE2}) are reduced to the following system:
    \begin{gather}\la{de1}V_1=K_1, \ K_2=0\end{gather}
and so potential $V$ has to satisfy the following equation:
\begin{gather}\la{de2A}V_{12}=0.\end{gather}

Equations (\ref{de1}), (\ref{DE2}) are solved by the following functions:
\begin{gather}\la{SO4}V=F(x_1)+G(x_2),  \  K=F(x_1)\end{gather}
where $F$ and $G$ are arbitrary functions. Up tho the term proportional to the Hamiltonian the related integral of motion (\ref{Q2}) is reduced to the following form:
\begin{gather}\la{Q5}Q=P_1^2-P_2^2+F(x_1)-G(x_2).\end{gather}

Let us summarize the obtained results. There exist five second order integrals of motion for the 2d Scr\"odinger equations. They are  presented in the following equations :
\begin{gather}\la{qq1}\hat Q_{(1)}=L^2+G(\varphi), \\\la{qq2} \hat Q_{(2)}=P_1^2-P_2^2+F(x_1)-G(x_2), \\\la{qq3}\hat  Q_{(3)}=P_1L+LP_1+\frac{x_1^2}{r}(F(r+x_2)+G(r-x_2)),\\\la{qq4} \hat Q_{(4)}=P_2L+LP_2+\frac{x_2^2}{r}(F(r+x_1)+G(r-x_1)),\\\la{qq5}\begin{split}&
Q_{(5)}=L_3^2+4\kappa P_1P_2+\frac{(x_1x_2-\kappa) F(\sqrt{r^4-16\kappa (x_1x_2-\kappa)} +(x_1x_2-\kappa))}{(\sqrt{r^4-16\kappa (x_1x_2-\kappa)} +r^4)\sqrt{r^4-16\kappa (x_1x_2-\kappa)}}\\&+\frac{G(\sqrt{r^4-16\kappa (x_1x_2-\kappa)} -(x_1x_2-\kappa))}{(\sqrt{r^4-16\kappa (x_1x_2-\kappa)} +r^4)\sqrt{r^4-16\kappa (x_1x_2-\kappa)}}
\end{split}\end{gather}
where $F(.)$ and $G(.)$  are functions whose arguments are fixed in the brackets.

 Notice that operators $\hat Q_{(3)}$ and $\hat Q_{(4)}$ are rotationally equivalent. They can be treated as components of the generalised Laplace-Runge-Lenz vector. In the particular cases when
\begin{gather}\la{SSS}\begin{split}&F(r+x_1) =-\frac{\alpha}{2(r+x_1)}, \ G(r-x_1)=\frac{\alpha}{2(r-x_1)},\\&
F(r+x_2) =\frac{\alpha}{2(r+x_2)}, \ G(r-x_2)=-\frac{\alpha}{2(r-x_2)}\end{split}\end{gather}
they are reduced to the following form
\begin{gather}\la{RL1} \hat Q_{(3)}=P_1L+LP_1-\frac{\alpha x_2}r, \ \hat Q_{(3)}=P_2L+LP_2+\frac{\alpha x_1}{r}\end{gather} and are nothing but  component of the 2d version of this vector. They are integrals of motion of the Schr\"odinger equation with the Coulomb potential.

For $F(.)$ and $G(.)$ arbitrary any of operators (\ref{qq1})-- (\ref{qq5})  serves as the integral of motion for the integrable Schr\"odinger equations with the special but rather general potentials  fixed in equations (\ref{SO1}), (\ref{SO2}), (\ref{SO3}) with $\tilde F=(r+x1)F, \tilde G=(r-x1)G$ and (\ref{SO4}) . Moreover, for some particular $F(.)$ and $G(.)$  operators (\ref{qq1})-- (\ref{qq4}) are integrals of motion for superintegrable systems like it is for the case presented in (\ref{SSS}).

Thus we complete our analysis of integrable systems admitting second order integrals of motion and are ready to consider the superintegrable systems.
\subsection{Superintegrable systems}
By definition 2d superintegrable systems admit two integrals of motion. We have classified all inequivalent  systems admitting a single integral of motion and show that they are defined up to specific arbitrary functions. However, for some particular versions of these functions the related Hamiltonian can admit  more than one integral. To discover these version it is sufficient to consider the systems of equations including the pairs of equations from the set including the consistency conditions  (\ref{CON1}), (\ref{DE4}), (\ref{de2A}). In addition, the condition (\ref{DE4}) should be added by its mirror version obtained by the inversion $x_1\to x_2, x_2\to -x_1$:
\begin{gather}\la{DDE4}x_2(V_{22}-V_{11})+2 x_1V_{12}-3(x_2V_1-x_1V_2)=0.\end{gather}

Let parameter $\kappa$ is trivial then  system (\ref{DE4}), (\ref{de2A}) is solved by the following function
\begin{gather}\la{v1}V =V_0+V_1+V_2\end{gather}
where
\begin{gather}\la{v1a}V_0=\frac{\alpha}{r}, \ V_1=\frac{\mu}{x_1^2}, \ V_2=\nu\frac{x_2}{x_1^2r}\end{gather}
and $\alpha, \mu, \nu$ are arbitrary parameters. The related integrals of motion have the form presented in (\ref{Q1}) and (\ref{QQ}) where $\mu^{(0,0)}$ are functions whose explicit form can be easily calculated solving equations   while for the systems including equations (\ref{DE3}) and (\ref{DE41}) where potential $V$ is fixed by relation (\ref{v1}). As a result we obtain these integrals in the following form:
\begin{gather}\la{qq1a}Q_1=Q_{(1)}, \ \ Q_2=Q_{(2)}\end{gather}
where
\begin{gather}\la{q1}Q_{(1)}=L^2+r^2(V_1+V_2),\\\la{q1b} \ Q_{(2)}=P_1L+L P_1-F_{(2)}\end{gather}
and $F_{(2)}=\p_{x_2}V$.

For the system including equations (\ref{DE4}) and (\ref{de2A}) the solutions look as given in (\ref{v1}), where
\begin{gather}\la{v2}V_0=\alpha r^2,  \ \ V_1=\frac {\nu}{x_1^2}, \ \ V_2=3\alpha x_2^2 +2\mu x_2, \end{gather}
while the corresponding integrals of motion are given by the following formulae:
\begin{gather}\la{qq2a}Q_3=Q_{(3)}, \ Q_4=Q_{(2)}\end{gather}
where
\begin{gather}\la{q2}\begin{split}&Q_{(3)}=P_1^2-P_2^2+\cos(2\varphi) V_0+V_1-V_2\end{split}\end{gather}
and $F_{(2)}=-2\alpha x_1^2x_2-\mu x_1^2+2\nu\frac{ x_2}{x_1^2}$.

The next system we consider includes equations (\ref{CON1}) and (\ref{de2A}). It is solved by  function (\ref{v1}) where
\begin{gather}\la{F0}V_0= \omega r^2, \ V_1=\frac{\mu}{x_1^2}, \ V_2=\frac{\nu}{x_2^2}\end{gather}
provided parameter $\kappa$ in (\ref{CON1}) is trivial. The related integrals of motion are given by equations (\ref{Q1}) and  (\ref{Q5}) where $\mu^{(0,0)}$ are functions solving the systems (\ref{DE3})
and (\ref{DE41}) correspondingly. In other words, we have again two integrals of motion whose explicit form is fixed in the following equation:
\begin{gather}\la{q3} Q_5=Q_{(3)}, \ \ Q_6= Q_{(2)}\end{gather}
where $F_{(2)}=-2\alpha x_1^2x_2-\mu x_1^2+2\nu\frac{ x_2}{x_1^2}.$

Finally, solving the system including equation (\ref{DE4}) and (\ref{DDE4}) we come to the following potential
\begin{gather}\la{v4}V=\frac{\alpha+\mu \sqrt{r+x_1}+\nu \sqrt{r-x_1}}{r}\end{gather}
and the following integrals of motion admitted by the related Schr\"odinger equation:
\begin{gather}\la{q4}Q_7=Q_{(2)}, \ Q_8=Q_{(4)}\end{gather}
where $F_{(2)}=\frac{\alpha x_2}r+\frac{x_1}{r}(\nu\sqrt{r+x_1}-\mu\sqrt{r-x_1})$ and
\begin{gather}\la{q41} Q_{(4)}=P_2 L+L P_2+\frac{\alpha x_1}r+\frac{x_2}{r}(\nu\sqrt{r+x_1}-\mu\sqrt{r-x_1}).\end{gather}

The remaining pairs of the consistency conditions, i.e., the systems including equations  (\ref{DE4}) and  (\ref{DDE4}), (\ref{de2A})  and (\ref{DDE4}), (\ref{CON1}) and  (\ref{DDE4}) are rotationally equivalent to the pairs of equations considered in the above.

Thus using the approach based on the direct solution of the determining equations we easily recover the fundamental results obtained in papers \cite{wint1}, \cite{wint2} and a bit more contemporary paper \cite{Pog}. The results presented in equations (\ref{v1})-(\ref{q3}) are in perfect accordance with  ones presented in paper \cite{Pog}. In addition, equations (\ref{v4}) and (\ref{q4}) represent a bit more elegant and slightly corrected version of the results given in the mentioned paper, compare (\ref{q4}) with equations
(62), (63) in \cite{Pog}.

Let us collect the obtained results in the following table were  we denote $V=V_{(1)}+V_{(2)}$ and represent the potential components $V=V_{(1)}$ and $V=V_{(2)}$ explicitly together with the related integrals of motion.

\vspace{2mm}

Table 1. Potential terms and integrals of motion.

\vspace{2mm}

\begin{tabular}{c c c }

\hline

\vspace{1.5mm}

 No&\text {Potential terms} &\text{Integrals of motion}\\
\hline\\
1\vspace{1.5mm}&$V_{(1)}=F(r), \ V_{(2)}=\frac{G(\varphi)}{r^2}$&$Q=L^2+G(\varphi)$\\
2\vspace{1.5mm}&$V_{(1)}=\frac{F\left(\sqrt{r^4-16\kappa (x_1x_2-\kappa)}+r^2\right)}{\sqrt{r^4-16\kappa (x_1x_2-\kappa)}}$&$Q=L^2+4\kappa P_1P_2+\frac{(x_1x_2+\kappa) V_{(1)}}{\sqrt{r^4-16\kappa (x_1x_2-\kappa)} +r^2 }$\\
&$V_{(2)}=\frac{G\left(\sqrt{r^4-16\kappa (x_1x_2-\kappa)}-r^2\right)}{\sqrt{r^4-16\kappa (x_1x_2-\kappa)}}$&$+\frac{(x_1x_2+\kappa) V_{(2)}}{\sqrt{r^4-16\kappa (x_1x_2-\kappa)} -r^2 }$\\
3\vspace{1.5mm}&$V_{(1)}=\frac{F(r+x_1)}r, \ V_{(2)}=\frac{G(r-x_1)}r$&$P_1L_3+L_3P_1-V_{(1)}(r-x_1)-V_{(2)}(r+x_1)$\\
4\vspace{1.5mm}&$V_{(1)}=F(x_1), \ V_{(2)}=G(x_2)$&$P_1^2-P_2^2+F(x_1)-G(x_2)$\\
5\vspace{1.5mm}&$V_{(1)}=\frac{\alpha}{r}, \ V_{(2)}=\frac{\mu r+\nu x_2}{r x_1^2}$&$L^2+r^2V_{(2)}, \ \ P_1L+L P_1+x_2V_{(1)}+2rV_{(2)}-\frac{\mu}{r}$\\
6\vspace{1.5mm}&$V_{(1)}=\mu x_1^2+\frac{\alpha}{x_1^2}, \ V_{(2)}=4\mu x_2^2$&$\begin{array}{l}P_1^2-P_2^2+V_{(1)}-V_{(2)},\\P_1L+LP_1-2\mu x_2x_1^2+\frac{\nu}2 x_1^2+\frac{2\alpha x_2}{x_1^2}\end{array}$\\
7\vspace{1.5mm}&$V_{(1)}=\omega r^2, \ V_{(2)}=\frac{\mu}{x_1^2}+\frac{\nu}{x_2^2}$&$P_1^2-P_2^2+\omega (x_1^2-x_2^2)+\frac\mu{x_1^2}-\frac\nu{x_2^2},\ \ L^2+r^2 V_{(2)}$\\
8\vspace{1.5mm}&$V_{(1)}=\frac{\alpha}{r}, \  V_{(2)}=\frac{\mu \sqrt{r+x_1}+\nu \sqrt{r-x_1}}{r}$&
$\begin{array}{l}P_1L+L P_1+x_2V_{(1)}+\frac{x_1}{r}(\nu\sqrt{r+x_1}-\mu\sqrt{r-x_1}),\\P_2 L+L P_2+x_1V_{(1)}+\frac{x_2}{r}(\nu\sqrt{r+x_1}-\mu\sqrt{r-x_1})\end{array}$\\\hline
\end{tabular}

\vspace{2mm}

The table represents both integrable systems (Items 1-4) and supereintegrable ones (Items 5-8).

\section{Fourth order integrals of motion}
\subsection{Preliminary notes}

A systematic way to the classification of the fourth order integrals of motion which can be admitted by Hamiltonian (\ref{e1}) includes the following steps.

First it is convenient to represent such integrals in the following form:
\begin{gather}\la{Q_01}\begin{split}& Q=\frac14(\{\{\mu^{(4,0)},P_1^2\},P_1^2 \}+\{\{\mu^{(3,1)},P_1^2\},P_1P_2 \}+\{\{\mu^{(2,2)},P_1^2\},P_2^2 \}\\&+\{\{\mu^{(1,3)},P_2^2\},P_1P_2 \}+\{\{\mu^{(0,4)},P_2^2\},P_2^2 \})\\&+\frac12(\{\mu^{(2,0)},P_1^2\}+\{\mu^{(1,1)},P_1 P_2\}+\{\mu^{(0,2)},P_2^2\})+\mu^{(0,0)}\end{split}\end{gather}
where $\mu^{(a,b)}$ are yet unknown functions of $x_1$ and $x_2$.

In contrast with (\ref{Q2}) formula (\ref{Q_01}) includes the anticommutators of the second powers of the momenta with the unknown functions while in (\ref{Q2}) we used the first powers.

The second step is to evolute the commutator of operators (\ref{e1}) and (\ref{Q_01}) and equate to zero the coefficients for the same products of momenta. As a result we come to the following system of the determining equations:
\begin{gather}\la{2222}\begin{split}&\mu^{(4,0)}_1=0, \ \mu^{(0,4)}_2=0,\\&\mu^{(4,0)}_2+\mu^{(3,1)}_1=0, \  \mu^{(0,4)}_1+\mu^{(1,3)}_2=0,\\&\mu^{(2,2)}_1+\mu^{(3,1)}_2=0,  \ \mu^{(2,2)}_2+\mu^{(1,3)}_1=0, \end{split}\\\la{222}\begin{split}&4\mu^{(4,0)}V_1+\mu^{(3,1)}V_2-2\mu^{(2,0)}_1=0,\\&
3\mu^{(3,1)}V_1+2\mu^{(2,2)}V_1-2\mu^{(2,0)}_2-2\mu^{(1,1)}_1=0,\\&
3\mu^{(1,3)}V_2+2\mu^{(2,2)}V_2-2\mu^{(2,0)}_1-2\mu^{(1,1)}_2=0,\\&
4\mu^{(0,4)}V_2+\mu^{(1,2)}V_1-2\mu^{(0,2)}_2=0,\\&
2\mu^{(2,0)}V_1+\mu^{(1,1)}V_2-2\mu^{(0,0)}_1=0,\\&
2\mu^{(0,2)}V_2+\mu^{(1,1)}V_1-2\mu^{(0,0)}_2=0.\end{split}\end{gather}

Equations (\ref{2222}) define the Killing tensor of rank four. The exact form of this tensor is well known, refer, e.g., to \cite{N2}. It is the fourth order polynomial in $x_a$ including 15 arbitrary coefficients. For any combination of these coefficients we have a different version of the remaining determining equations (\ref{222}) which is not necessary consistent, so the generic problem of classification of 2d quantum systems is rather complicated \cite{n3:5, n3:6}. We will not search for all its  solutions but consider a special subclass of them which can be discovered in a rather simple way.

In the previous section we present eight second order integrals of motion $Q_1, Q_2, ..., Q_8$ admitted by the 2d superintegrable systems. Of course the products of these operators also are integrals of motion for these systems. However, it happens that there exist another superintegrable systems
admitting four order integrals of motion which are slightly modified products of second order ones. We say that such created higher order integral of motion are induced by lower order ones.  This observations opens an effective whey for constructing superintegrable systems with higher order superintegrability.
In this section we discuss just the fourth order induced integrals of motion, but they exist for more high orders too.

Let the postulated second order integrability is caused by the acceptance of integral of motion of generic form (\ref{qq1}).

The second order integrals of motion admitted by superintegrable systems are present in formulae (\ref{q1}), (\ref{q2}), (\ref{q3}) and (\ref{qq1}). Let us consider the products of these operators which potentially can induce the fourth order superintegrability. Supposing that the systems with four order superintegrability admit one of the second order integrals (\ref{qq1}). than we can construct the following inequivalent  products:
\begin{gather}\la{qq5a} \tilde Q_{(1)}=Q_{(2)}^2, \ \tilde Q_{(2)}=Q_{(1)}Q_{(2)}+Q_{(2)}Q_{(1)}\end{gather}
and
\begin{gather}\la{qq6}\tilde Q_{(3)}=Q_{(6)}^2, \ \tilde Q_{(4)}=Q_{(5)}Q_{(6)}+Q_{(6)}Q_{(5)}.\end{gather}

\subsection{Four order superintegrability induced by  $\hat Q_{(2)}$}

Let us consider operator $\hat Q_{(2)}$ whose explicit form is presented in the following formula:
\begin{gather}\la{q10}Q_{(4)}=
\frac12\{L^2+r^2(V_1+V_2),P_1^2-P_2^2+\omega(x_1^2-x_2^2)+V_1-V_2\}.\end{gather}

 Formula (\ref{q10}) represents  a particular case of the generic operator (\ref{Q_01}) with
\begin{gather}\la{q6}\begin{split}&\mu^{(4,0)}=x_2^2, \ \mu^{(0,4)}=x_1^2, \ \mu^{(2,2)}=x_1^2-x_2^2, \\& \mu^{(3,1)}=-2x_1x_2, \ \mu^{(1,3)}=2x_1x_2,\end{split} \\\la{q7}\begin{split}&\mu^{(2,0)}= \frac{2\mu x_2^4+\nu x_1^4}{x_1^2x_2^2}+\mu+x_2^2(F(r)-2\omega x_2^2), \\&  \mu^{(0,2)} =-\frac{\mu x_2^4-2\nu x_1^4}{x_1^2x_2^2}-\nu+x_1^2(F(r)-2\omega x_2^2), \\& \mu^{(1,1)} =2\frac{\nu x_1^2-\mu x_1^2}{x_1x_2}, \
\mu^{(0,0)}=(1+\omega)r^2\left(\frac{\mu^2}{x_1^4}-\frac{\nu^2}{x_2^4}\right)+(\mu-\nu)F(r)+\tilde \mu^{(0,0)}
\end{split}\end{gather}
where $\tilde \mu^{(0,0)}=0$.

By construction operator $Q_{(2)}$ commutes with Hamiltonian (\ref{e1}) including potential (\ref{v1}),  (\ref{v1a}). This statement is supported by the fact that  functions  (\ref {q6}) solve equations  (\ref{2222}) and (\ref{222}).

But let us try to deform this potential by changing function $F(r)$. Analysing equations (\ref{222}) for the case when potential $V$ is given by equations (\ref{v1}), (\ref{v1a}) with {\it arbitrary} function $V_0=F(r)$ we find that this system is consistent in two cases, namely, when $F(r)=\omega r^2$, and when
\begin{gather}\la{Co}F(r)=\frac{\alpha}r.\end{gather}
In the first case the related equations (\ref{2222}) and (\ref{222})  are solved by functions (\ref {q6}) and (\ref{q7}) while for the Coulomb potential (\ref{Co}) we easily find the  solutions for $\mu^{(a,b)}$ which are given by equations (\ref{q6}) where $\omega=0$,   $F(r)$ is the Coulomb potential (\ref{Co}), and
\begin{gather*}\tilde \mu^{(0,0)}=\frac{\alpha(\mu x_2^4-\nu x_1^4)}{r^2x_1^2x_2^2}-\frac{\alpha^2(x_1^2-x_2^2)}{r^2}. \end{gather*}

Thus starting with the product of integrals of motion (\ref{q3}) and deforming the radial part of the related potential we construct a  system with fourth order superintegrability. The potential of this system looks as follows:
\begin{gather}\la{v18}V=\frac\alpha{r} +\frac\mu{x_1^2}+\frac\nu{x_2^2}\end{gather}
and is nothing but a particular case of Post-Winternitz potential. Notice that in our approach its deduction
 and construction of the related integral of motion needs rather simple calculations.
\subsection{Four order superintegrability induced by  $\tilde Q_{(1)}$}
The next fourth order integral of motion we consider is presented in (\ref{qq5a}) operator $\tilde Q_1$, i.e.,
\begin{gather}\la{q12}
\hat Q_1=Q_{(1)}^2=(P_1^2-P_2^2+V_1-V_2+\cos(2\varphi)V_0)^2\end{gather}
where $V_0, V_1$ and $V_2$ are functions fixed in (\ref{q2}).
It is a particular case of operator (\ref{Q_01}) where
\begin{gather}\la{q13}\mu^{(4,0)}=\mu^{(0,4)}=1, \ \mu^{(2,2)}=-2, \ \mu^{(1,3)}=\mu^{(3,1)}=0,\\\la{q13a}\begin{split}&
\mu^{(2,0)}=\mu^{(0,2)}=2(V_1-V_2+\cos(2\varphi)V_0), \\& \mu^{(1,1)}=0, \ \mu^{(0,0)}=(V_1-V_2+\cos(2\varphi)V_0)^2.\end{split}\end{gather}

By construction operator (\ref{q2}) is integral of motion of Hamiltonian (\ref{e1}) whose potential is fixed in (\ref{v3}), and functions (\ref{q13}) satisfy relations (\ref{2222}) and (\ref{222}).

Let us try to find more potentials compatible with the fourth order integral of motion whose highest   order terms in potentials are the same as in  (\ref{q13}). Solving equations (\ref{222}) for $\mu^{(a,b)}, a+b=4$ arbitrary $\mu^{(a,b)}, a+b=2$ and arbitrary potential $V$ we recover solutions (\ref{q13}). One more solution is present in the following formulae:
\begin{gather}\la{q14}\begin{split}&\mu^{(2,0)}=4\cos(2\varphi)(V_0-V_2)+2(V_1-V_2-V_0),\\&
\mu^{(0,2)}=4\cos(2\varphi)(V_2-V_0)+2(V_1-V_2-V_0),\\&
\mu^{(1,1)}=8\sin(2\varphi)V_1\end{split}\\\la{q15}
V=V_0+V_1+V_2.\end{gather}
where
\begin{gather}\la{v15}V_0 =\omega r^2, \ V_1=\frac{4\mu r^2}{(x_1^2-x_2^2)^2}, \ V_2=\frac{\nu r^2}{x_1^2x_2^2}.
\end{gather}

Thus starting with the supposition that Hamiltonian (\ref{e1}) admits two integrals of motion of the form  (\ref{qq1}) and (\ref{Q_01}), (\ref{q13}), we recover the $k=2$ TTW potential (\ref{v15}) . Notice that the related operator (\ref{Q_01}) can be represented in the following nice form:
\begin{gather}\la{q16}\hat Q_{(1)}=
(Q_{(3)}+2\sin(\varphi)^2(V_1-V_2))^2-2\left(\frac{V_1}{r^2}Q_{(1)}+
Q_{(1)}\frac{V_1}{r^2}\right)+F(x_1,x_2)\end{gather}
where $Q_{(1)}$ and $Q_{(3)}$ are operators (\ref{q1}) and (\ref{q2}) including potentials (\ref{v15}), and
\begin{gather*}F(x_1,x_2)=4\cos(2\varphi)^2V_1(V_2-V_0 ) -2\sin(2\varphi)^2V_0V_2.\end{gather*}

In other words, the founded fourth order integral of motion is a second order polynomial in the second order ones whose coefficients are function of the potential and Euler angle.

One more representation of the considered integral which we will use in the following is a linear combination of  (\ref{q16}) and the squared Hamiltonian:
\begin{gather}\la{q16a} \begin{split}&\tilde Q=\frac14(H^2-4Q)\\&=\left(P_1P_2+\frac{x_1x_2}{r^2}(V_{(0)}-V_{(1)})\right)^2+\mu\left(\frac{P_1^2}{x_2^2}+\frac{P_2^2}{x_1^2}\right)
+\frac{x_1^2x_2^2}{r^4}V_{(2)}(V_{(2)}+2V_{(1)}).\end{split} \end{gather}
This representation has the simplest possible form of the leading terms which is reduced to the only one, i.e. $P_1^2P_2^2.$

\subsection{Four order superintegrability induced by  $\tilde Q_{(3)}$ and  $\tilde Q_{(4)}$}
The next step is to consider operators $\tilde Q_{(3)}$ and $\tilde Q_{(4)}$ presented in  equation (\ref{qq6}).
Operator $\tilde Q_{(3)}$ also induces the superintegrable system with fourth order integrability. However the related potential terms are given by the same equation (\ref{v18}) as in the case obtained for integral $\tilde Q_{(1)}$. This fact is predictable since the leading terms in $\tilde Q_{(3)}$ and $\tilde Q_{(1)}$ , i.e., the terms of fourth power in momenta, are rotationally equivalent.

Considering operator $\tilde Q_{(4)}$ we come to the following coefficients for the leading terms:
\begin{gather}\la{q18} \mu^{(4,0)}=-3 x_2^2, \ \mu^{(3,1)}=3 x_1 x_2^2, \ \mu^{(2,2)}, \ \mu^{(1,3)}=x_1^3,  \ \mu^{(0,4)}=0.\end{gather}

The system of equations (\ref{222}), (\ref{q18}) is rather complicated. We will not search for its solutions since it has been done in paper  \cite{n3:4}. Notice that the related potential can be expressed via  the Painleve6 transcendent.

\section{System with eight  order integrability}

In previous section we successfully construct the fourth order integrals of motion inducted by the second order ones. Let us show that the same approach is effective for integrals of motion of eight order.

As we show the system whose potential is given by equation (\ref{q15}), (\ref{q16}) admits two integrals of motion presented by relations (\ref{q1}) and (\ref{q16a}). Let us consider their symmetrized product, i.e., the following operator:
\begin{gather}\la{q17}\begin{split}&\hat Q=\frac12\left\{\left(P_1P_2+\frac{x_1x_2}{r^2}(V_{(0)}-V_{(1)})\right)^2+
\mu\left(\frac{P_1^2}{x_2^2}+\frac{P_2^2}{x_1^2}\right)
+\frac{x_1^2x_2^2}{r^4}V_{(2)}(V_{(2)}+2V_{(1)},\right.\\&\left.L^2+r^2(V_{(1)}+V_{(2)})\right\}.\end{split}\end{gather}

Operator (\ref{q17}) by construction commutes with the Hamiltonian including potential  (\ref{q15}), (\ref{q16}). Like in section 3.2, let us ask the question wether this potential  is unique. To answer   this question we can try to find the general solution of the determining equations.  But in fact it is not necessary in view of the following observation.

Operator (\ref{q17}) is a product of operators (\ref{q1}) and (\ref{q17}). On the other hand, it leading terms are the same as in the product of the squared operators (\ref{qq3}) and  (\ref{qq4}). The latter operators are perfectly compatible with the Coulomb potential. Thus just this potential can change the oscillator term $V_0$ in (\ref{q16}). So in fact the compatibility of the integral of motion with the leading terms present in (\ref{q17}) with potentials

\begin{gather}\la{v20}V_0=\frac{\alpha}{r}, \ V_1=\frac{4\nu r^2}{x_1^2+x_2^2}, \ V_2=\frac{\nu r^2}{x_1^2x_2^2}\end{gather}
is practically evident, and everything we need is to calculate the remaining, i.e., non-leading terms.  This is not too easy task, but there is one lack point. Namely, since for $\alpha$ trivial these terms are are easy calculated using definition (\ref{q18}) where $V_{(0)}=0$. Moreover, if $\alpha$ is nontrivial  the six order terms can depend on $V_0$ only linearly. Using these speculations we obtain these terms in the following form:
\begin{gather}\la{q19}\begin{split}&\mu^{(6,0)}=\mu x_2^2,  \ \  \mu^{(0,6)}=\mu x_1^2, \\
&\mu^{(5,1)}=-2\frac{x_1 x_2^3}{r^2}(x_2^2 V_{(1)}+2x_1^2V_{(2)})+\tilde\mu^{(5,1)},\\
&\mu^{(1,5)}=-x_2^3x_1V_0-2\frac{x_2 x_1^3}{r^2}(x_1^2 V_{(1)}+2x_2^2V_{(2)})+\tilde \mu^{(1,5)}, \\
&\mu^{(2,4)}= 6\mu x_2^2+\frac{8x_1^4x_2^2V_1}{r^2}+\frac{\mu x_1^4}{x_2^2}+2(V_1+V_2)r^2x_1^2+\tilde \mu^{(2,4)},
\\&
\mu^{(4,2)} = 6\mu x_1^2+\frac{8x_1^2x_2^4V_1}{r^2}+\frac{\mu x_2^4}{x_1^2}+2(V_1+V_2)r^2x_2^2+\tilde\mu^{(4,2)}, \\&
\mu^{(3,3)} = -\frac{4 x_1x_2(x_1^4+x_2^4)}{r^2}V_2-\frac{12x_1^3x_2^3V_1}{r^2}+
(V_1+V_2)r^2)x_2x_1+\tilde \mu^{(3,3)}\end{split}\end{gather}
where
\begin{gather}\begin{split}\la{q22}& \tilde \mu^{(5,1)}=-x_2x_1^3V_0, \  \ \tilde \mu^{(1,5)}=-x_2^3x_1V_0, \ \tilde \mu^{(3,3)} =-3x_1x_2r^2V_0,\\&\tilde\mu^{(2,4)}=(3x_2^2x_1^2+x_1^4)V_0, \ \tilde\mu^{(2,4)}=(3x_2^2x_1^2+x_1^4)V_0.\end{split}\end{gather}

The next step is to solve the determining equations which can be obtained by evolute  the commutator of operator the extended operator (\ref{q18}) with the Hamiltonian. The extended version of this operator  looks as follows:
\begin{gather}\begin{split}\la{q23}&\hat Q_e=\hat Q+(\tilde \mu^{(5,1)}\cdot P_1P_2\cdot P_1^2\cdot P_1^2)+
+( \mu^{(1,5)}\cdot P_1P_2\cdot P_2^2\cdot P_2^2)\\&+(\mu^{(4,2)}\cdot P_2^2\cdot P_1^2\cdot P_1^2)+( \mu^{(2,4)}\cdot P_1^2\cdot P_2^2\cdot P_1^2)+( \mu^{(3,3)}\cdot P_2^2\cdot P_1^2\cdot P_1P_2)\\&+(\mu^{(4,0)}\cdot P_1^2\cdot P_1^2)+(\mu^{(0,4)}\cdot P_2^2\cdot P_2^2\}+(\mu^{(2,2)}\cdot P_1^2\cdot P_2^2)\\&+(\mu^{(3,1)}\cdot P_1^2\cdot P_1P_2)+(\mu^{(1,3)}\cdot P_2^2\cdot P_1P_2)+\frac12\{ \mu^{(2,0)}, P_1^2,\}\\&+\frac12\{ \mu^{(0,2)}, P_2^2\}+\frac12\{ \mu^{(1,1)}, P_1P_2\}+\mu^{(0,0)}\end{split}\end{gather}
where $\tilde \mu^{(a,b)}$ are functions specified in (\ref{q22}), $\mu^{(a,b)}$ are functions being yet unknown, and symbol $(\tilde \mu^{(a,b)}\cdot Q_1 \cdot Q_2 \cdot Q_3)$  denotes the symmetrized product of function $\tilde \mu^{(a,b)}$ with the commuting operators $Q_1, Q_2, Q_3$, i.e.,
\begin{gather}\la{q24}\begin{split}& (\tilde \mu^{(a,b)}\cdot Q_1 \cdot Q_2 \cdot Q_3)=\frac18(\tilde \mu^{(a,b)} Q_1  Q_2  Q_3+
 Q_1\tilde \mu^{(a,b)}  Q_2  Q_3+Q_2 \tilde \mu^{(a,b)} Q_1  Q_3\\&+Q_3 \tilde \mu^{(a,b)} Q_1  Q_2+Q_2 Q_3\tilde \mu^{(a,b)} Q_1  +Q_1 Q_3\tilde \mu^{(a,b)} Q_2+ Q_1Q_3\tilde \mu^{(a,b)}  Q_2  +\tilde \mu^{(a,b)}  Q_2 Q_1Q_3)\end{split} \end{gather}
 and $( \mu^{(a,b)}\cdot Q_1\cdot Q_2) =\{\{\mu^{(a,b)},Q_1,\},Q_2\}$.

 Calculating the commutator of operator (\ref{q23}) with the Hamiltonian and equating it to zero we again come to equations (\ref{222}), but equations  (\ref{2222}) should be replaced by the following ones:
\begin{gather}\la{22222}\begin{split}&6\mu^{(6,0)}V_1+\mu^{(5,1)}V_2-\mu^{(4,0)}_1=0,\\&
5\mu^{(5,1)}V_1+2\mu^{(4,2)}V_2-2\mu^{(4,0)}_2-2\mu^{(3,1)}_1=0,\\&
4\mu^{(4,2)}V_1+3\mu^{(3,3)}V_3-2\mu^{(3,1)}_2-2\mu^{(2,2)}_1=0,\\&
3\mu^{(3,3)}V_1+4\mu^{(2,4)}V_2-2\mu^{(1,3)}_1-2\mu^{(2,2)}_2=0,\\&
2\mu^{(2,4)}V_1+5\mu^{(1,5)}V_2-2\mu^{(0,4)}_1-2\mu^{(1,3)}_2=0,\\&
 6\mu^{(0,6)}V_2+\mu^{(1,5)}V_1-\mu^{(0,4)}_2=0\end{split}
\end{gather}

The last step is to solve the rather complicated system including equations (\ref{22222}) and (\ref{222}). It can be verified by the direct calculations that this system is solved by the following functions:
\begin{gather}\la{S}\begin{split}
&\mu^{(4,0)}=-\frac{r^4}{32}\sin(2 \varphi)^2((V_0^2)  +8 V_0 ((V_1+V_2) \cos( \varphi)^2+V_2)) ,\\&\mu^{(0,4)}=-\frac{r^4}{32}\sin(2 \varphi)^2((V_0^2) -8 V_0 ((V_1+V_2) \cos( \varphi)^2+V_2)),\\&\mu^{(3,1)}=\frac{V_0^2 r^4}{16} (\sin(4 \varphi)-6 \sin(2 \varphi))+\frac{V_0 r^4}4 ((\cos(2 \varphi)^2-6) (V_1+V_2)\\&+(3 V_1-V_2) \cos(2 \varphi)) \sin(2 \varphi),\\&\mu^{(1,3)}=\frac{V_0^2 r^4}{16} (\sin(4 \varphi)-6 \sin(2 \varphi))+\frac{V_0 r^4}4 ((\cos(2 \varphi)^2-6) (V_1+V_2)\\&+(3 V_1-V_2) \cos(2 \varphi)) \sin(2 \varphi),\\
&\mu^{(2,2)} = \frac{V_0^2r^4}4(7-3\cos(4\varphi))\\
&\mu^{(0,2)}=\frac{r^4V_0}{16} ((V_1+V_2) (4( V_1+ V_2) +V_0)  \cos(2 \varphi)^2+8 (V_1+2 V_2) (V_1+V_2)\\&-(12  (V_1+V_2)^2-(6 V_1+ V_2) V_0+V_0^2) \cos(2 \varphi) + V_0(5 V_1+2 V_2) +V_0^2) (\cos(2 \varphi)+1),\\&\mu^{(1,1)}=\frac{r^4V_0}2\sin(2 \varphi)(  (V_1+V_2) ((V_1+V_2) \cos(2 \varphi)^2-4 V_1-2 V_2)\\& -\frac14 ((V_1+V_2) \cos(2 \varphi)^2-7 V_1-5 V_2) V_0-\frac14V_0^2), \\&\mu^{(2,0)}=\frac{V_0 r^4}{16} ((V_1+V_2) (4( V_1+V_2 )+V_0 ) \cos(2 \varphi)^2+8 (V_1+2 V_2) (V_1+V_2)\\&-(V_0^2-(6 V_1+V_2) V_0-12 (V_1+V_2)^2) \cos(2 \varphi)+V_0^2+(5 V_1+2 V_2) V_0) (\cos(2 \varphi)+1),
\\&\mu^{(0,0)} = \frac1{64}\sin(2\varphi)^2(V_0^4+16V_0(V_1+V_2)^3
\\&+12(6V_1+V_2)(V_1+V_2)V_0^2+4V_0^3(2V_1-3V_2))
\end{split}\end{gather}
where we ignore the terms independent on $V_0$ since they are included into the first term in the right hand side of equation (\ref{q23}).

Thus we prove that the 2d Schr\"odinger equation whose  potential is a sum of functions (\ref{v20}) admits the eight order integral of motion whose explicit form is given by formulae  (\ref{q19}), (\ref{q23}), (\ref{q24}) and (\ref{22222}).

Notice that these a bit cumbersome formulae are much more simple than the ones presented in \cite{Tur} for the same order integral of motion. One more advantage of our presentation is that the direct verification of the formulated results is rather simple and is reduced to verification that functions (\ref{S}) added by the terms included into the first term present in  do satisfy equations (\ref{222}) and (\ref{22222}).

\section{Discussion}Let us summarize the results presented in the above.

First we add  the classical results presented in \cite{wint1, wint2} and make the classification of 2d Hamiltonians which are integrable but not superintegrable. At the best of my knowledge  two of them, namely, presented in Items 2 and 3 of the table given above are new.

Secondly, we propose the algorithm for constructing the systems with higher order integrability, which is not universal but rather effective. It is well known that the leading part of any order integrals of motion  belongs to the enveloping algebra of the Lie algebra of the Euclid group. However, this knowledge does not helps to find such elements of the mentioned algebra which generate higher order integrals of motion.

Our idea is to construct integrals of motion of even order $n$ starting with the leading terms of bilinear combinations of integrals integrals of motion of order $\frac{n}2$. We show that this idea perfectly works for the fourth order integrals of motion. Doing this find two new integrals of motion admitted by the 2d Schr\"odinger equations.

Potentials (\ref{v18}) and (\ref{v20}) are a particular case of the Post-Winternitz ones, and the superintegrability of the related Schr\"odinger equation was declared in paper \cite{n3:7} The reason why we call it new consists in the fact that we prove that it admits polynomial integrals of motion which generate the fourth and the eights order superintegrability. The integrals of motion presented in  \cite{ n3:7} in fact are valid only for classical mechanical system. The authors of \cite{ n3:7} declared, that  "there is still no proof that the integrals of the
motion can be written as polynomials in the momenta of degree $2k$ for integer $k$". We present the requested integrals of motion  $k=2$ and $k=4$.

Thus our approach in searching of higher order integrals of motion appears to be rather effective.
Surely there exist a serious challenge to continue the search for  integrals of motion of more high order, and also for integrable but not superintegrable systems with high order integrability. This work is in progress.
  

\begin{thebibliography}{99}


  \bibitem{wint1}P. Winternitz, J. Smorodinsky, M. Uhli\u{r}, and I. Fri\u{s},
 Symmetry groups in classical and quantum mechanics. Yad. Fiz. {\bf 4},
 625-635 (1966) (English translation: Sov. J. Nucl. Phys. {\bf 4},
444-450 (1967)).

\bibitem{wint2}A. Makarov, J. Smorodinsky, Kh. Valiev and P. Winternitz, A systematic search for
    non-relativistic systems with dynamical
symmetries. Nuovo Cim. A {\bf  52}, 1061-1084 (1967).

\bibitem{Pog}  E. G.Kalnins, W. A. Miller Jr and G. S. Pogosyan, Superintegrability and associated polynomial solutions: Euclidean space and the sphere in two dimensions. {J. Math. Phys.} {\bf
    37}, 6439-6467 (1996)

 \bibitem{wint01}W  Miller, Jr, S . Post and  P. Winternitz,
Classical and Quantum Superintegrability with Applications.
 { J. Phys. A: Math. Theor.} {\bf 46}  423001 (2013)

 \bibitem{w6} P. Winternitz  and I. Yurdusen
Integrable and superintegrable systems with spin. { J. Math. Phys.}
{\bf 47}  103509 (2006)

\bibitem{w7} P. Winternitz I. Yurdusen, Integrable and superintegrable
systems with spin in three-dimensional euclidean space. { J.Phys. A: Math. Theor.} {\bf 42}
 38523 (2009)

\bibitem{w8} J -F D\'esilets, P. Winternitz and I. Yurdusen, Superintegrable systems with spin and
    second-order
integrals of motion {\it Phys. A: Math. Theor.} {\bf 45} 475201 ( 2012)

\bibitem{Yu} F. T\"urkkan, O. O. Tuncer and I. Yurduşen, Superintegrability in the Interaction of Two Particles with Spin: First-Order Pseudo-Scalar Integrals of Motion
SIGMA {\bf 22} 118 (2026)

     \bibitem{N5}A. G.  Nikitin, Matrix superpotentials and superintegrable systems
     for arbitrary spin. { J. Phys. A: Math. Theor.} {\bf 45}
     225205 (2012 )

 \bibitem{N1} A. G.  Nikitin, New exactly solvable systems with Fock
    symmetry. { J. Phys. A: Math. Theor.} {\bf 45}
     485204 (2012)

 \bibitem{N6} A. G. Nikitin, Laplace-Runge-Lenz vector with spin in any dimension
     { J. Phys. A: Math. Theor.} {\bf 47} 375201 (2014)
  \bibitem{Mar}Ian Marquette and Pavel Winternitz. Higher order quantum superintegrability: a new
         Painleve
conjecture. Integrability, Supersymmetry and Coherent States. Springer, Cham, pp. 103-131.
 (2019).


\bibitem{Tur} F. Tremblay, A.V. Turbiner and P. Winternitz,
An infinite family of solvable and integrable quantum systems on a plane,
 J. Phys. A: Math. Theor. {\bf 42}  242001(2009)


\bibitem{Mar1}I.  Marquette,  Superintegrability with third order integrals of motion, cubic algebras, and supersymmetric quantum mechanics. II. Painlevé transcendent potentials. J. Phys. A: Math. Theor. {\bf 50}  095202 (2009)

\bibitem{Mar2}I. Marquette, Superintegrability with third order integrals of motion, cubic algebras, and supersymmetric quantum mechanics. I. Rational function potentials. Journal of mathematical physics, {\bf 50} 012101 (2009).
    

  \bibitem{AGN1} A. G. Nikitin, Higher-order symmetry operators for Schr\"odinger equation. In CRM
      Proceedings
and Lecture Notes (AMS), {\bf 37} , 137–144 (2004).

\bibitem{n3:1} J. Drach, C.R. , Sur
l'intégration logique des équations de la dynamique à deux variables: Forces conservatrices. Acad. Sci. III,  {\bf 200}, 22 (1935), {\bf 200} 599 (1935)

 \bibitem{Tsi} A.V.Tsiganov,
The Drach superintegrable systems. J.Math.Phys. A {\bf 33}, 7407 (2000).

\bibitem{n3:3} J. Gravel and P. Winternitz, Superintegrability with third-order integrals in quantum and classical mechanics, J. Math. Phys. {\bf 43} 5902 (2002)

\bibitem{n3:4} J. Marquette and P. Wintrnitz, Superintegrable systems with third-order integrals of motion. J. Phys. A: Math. Theor. {\bf 41} 304031 (2008)




\bibitem{n3:5}A. M. Escobar-Ruiz, J. L Vieyra, P.  Winternitz and I. Yurduşen,  Fourth-order superintegrable systems separating in polar coordinates. II. Standard potentials. J. Phys. A-Math. Theor. {\bf 51} 455202  (2018)

\bibitem{n3:6} A. M. Escobar-Ruiz, J. L Vieyra, P.  Winternitz and I. Yurduşen, Fourth order superintegrable
systems separating in Polar coordinates. I. Exotic Potentials J. Phys. A-Math. Theor. {\bf 50}
495206 (2018)

   \bibitem{N23} A. G. Nikitin, Superintegrable and shape invariant systems with position dependent mass.  J. Phys. A: Math. Theor. {\bf 48} 335201 (2015)

\bibitem {N24} A. G. Nikitin, Integrable and superintegrable quantum mechanical systems with position dependent masses invariant with respect to one parametric Lie groups. 2. Systems with dilatation and shift symmetries. J. Phys. A: Math. Theor.
{\bf 58} 145201 (2025)

\bibitem{N25}A. G. Nikitin, Integrable and superintegrable quantum mechanical systems with position dependent masses invariant with respect to one parametric Lie groups. 1. Systems with cylindric symmetry. J. Phys. A: Math. Theor. {\bf 57} 265201 (2024)


\bibitem{n3:7}S. Post and P.  Winternitz,  An infinite family of superintegrable deformations of the Coulomb potential. J. Phys. A: Math. Theor. {\bf  43} 22200 (2010).


\bibitem{N2}A. G.  Nikitin, Generalized Killing tensors of arbitrary rank and order. Ukrainian Mathematical Journal {\bf 43} 734-743 (1991)
\end{thebibliography}
\end{document}